\documentclass[aps,prb,reprint,superscriptaddress,amsmath,amssymb]{revtex4-2}

\usepackage{graphicx}% Include figure files
\usepackage{dcolumn}% Align table columns on decimal point
\usepackage{bm}% bold math
\usepackage{amsmath}
\usepackage{adjustbox}
\usepackage{xcolor}

\begin{document}

\preprint{APS/123-QED}

\title{Interfacial Discontinuity of Excitonic Flux in WS$_2$–MoS$_2$ Lateral Heterostructures}

\author{Hassan Lamsaadi}
\email{hassan.lamsaadi@insa-toulouse.fr}
\affiliation{LPCNO-INSA, Universit\'e de Toulouse, Toulouse, France}

\author{Konstantinos Mourzidis}
\affiliation{LPCNO-INSA, Universit\'e de Toulouse, Toulouse, France}
\author{Dionysios M. Maratos}
\affiliation{Institute of Chemical Engineering, Foundation for Research and Technology-Hellas, Stadiou str., Platani, 26504 Patras, Greece}
\author{Vibhooti Shekhawat}
\affiliation{LPCNO-INSA, Universit\'e de Toulouse, Toulouse, France}
\author{Nicolas Gauquelin}
\affiliation{EMAT, Departement Fysica, Universiteit, Antwerpen, Antwerpen B-2020, Belgium}
\author{Johan Verbeeck}
\affiliation{EMAT, Departement Fysica, Universiteit, Antwerpen, Antwerpen B-2020, Belgium}
\author{Aurelien Cuche}
\affiliation{CEMES-CNRS, Universit\'e de Toulouse, Toulouse, France}
\author{Gonzague Agez}
\affiliation{CEMES-CNRS, Universit\'e de Toulouse, Toulouse, France}
\author{John Parthenios}
\affiliation{Institute of Chemical Engineering, Foundation for Research and Technology-Hellas, Stadiou str., Platani, 26504 Patras, Greece}
\author{George Kioseoglou}
\affiliation{Institute of Electronic Structure and Laser, Foundation for Research and Technology-Hellas, Heraklion 70013, Greece}
\affiliation{Department of Materials Science and Engineering, University of Crete, Heraklion 70013, Greece}
\author{Konstantinos Papagelis}
\affiliation{School of Physics, Department of Solid-State Physics, Aristotle University of Thessaloniki, Thessaloniki 54124, Greece}
\affiliation{Institute of Accelerating Systems and Applications, National Kapodistrian University of Athens, 15784 Athens, Greece}

\author{Laurent Lombez}
\affiliation{LPCNO-INSA, Universit\'e de Toulouse, Toulouse, France}
\author{Pierre Renucci}
\affiliation{LPCNO-INSA, Universit\'e de Toulouse, Toulouse, France}
\author{Xavier Marie}
\affiliation{LPCNO-INSA, Universit\'e de Toulouse, Toulouse, France}
\author{Kenji Watanabe}
\affiliation{Research Center for Functional Materials, National Institute for Materials Science, 1-1 Namiki, Tsukuba 305-0044, Japan}
\author{Takashi Taniguchi}
\affiliation{International Center for Materials Nanoarchitectonics, National Institute for Materials Science, 1-1 Namiki, Tsukuba 305-0044, Japan}
\author{Nicolas Combe}
\affiliation{CEMES-CNRS, Universit\'e de Toulouse, Toulouse, France}
\author{Andrea Balocchi}
\affiliation{LPCNO-INSA, Universit\'e de Toulouse, Toulouse, France}
\author{Ioannis Paradisanos}
\affiliation{Institute of Electronic Structure and Laser, Foundation for Research and Technology-Hellas, Heraklion 70013, Greece}
\affiliation{Department of Materials Science and Engineering, University of Crete, Heraklion 70013, Greece}
\author{Vincent Paillard}
\affiliation{CEMES-CNRS, Universit\'e de Toulouse, Toulouse, France}

\author{Jean-Marie Poumirol}
\email{jean-marie.poumirol@cemes.fr}
\affiliation{CEMES-CNRS, Universit\'e de Toulouse, Toulouse, France}

\date{\today}% It is always \today, today,

\begin{abstract}
Type-II band alignment in lateral heterojunctions (LHs) built of covalently bonded transition metal dichalcogenide monolayers (TMDs) has emerged as new platform for the exploration of novel and intriguing excitonic transport phenomena. The transport of neutral A excitons has recently attracted significant attention in LHs, as they primarily contribute to their room-temperature photoluminescence. However, the excitonic landscape of TMD monolayers extends beyond bright A-excitons to trions and dark states. These excitonic states have been largely overlooked, so their potential role in the interfacial energy transfer remains unexplored. In this work, we reveal that WS$_2$-MoS$_2$ LH imposes on both bright A and lower-energy excitons created in WS$_2$ to be driven into MoS$_2$ via a highly directional current. We thus introduce a new metric —the apparent current density— to quantify the experimentally observable component of the exciton current density at the junction, revealing an interfacial discontinuity in the A-exciton flux. This discontinuity reflects novel relaxation pathways specific to LHs, in which MoS$_2$ excitonic states are populated not only through the transfer of bright A excitons, but also through lower-energy excitonic states. More generally, our findings reveal the complexity of interfacial exciton conversion and open promising prospects for interfacial exciton engineering.
\end{abstract}

\maketitle

%\tableofcontents
\section{Introduction}
Transition metal dichalcogenide (TMD) monolayers have been the focus of extensive research in recent years, due to their intriguing optical and excitonic properties.\cite{koperski2017optical,qiu2015nonanalyticity,steinhoff2014influence,malic2018dark,mueller2018exciton} In particular, recent studies have placed significant emphasis on the manipulation of neutral excitons at room temperature in these materials. Their tight binding energies and notably high mobilities,\cite{rosati2020strain,wang2018colloquium,perea2022exciton} make them valuable active information carriers for excitonic circuits.\cite{high2008control,chen2023electrical} Indeed, the interaction of the photo-excitonic states has been demonstrated to facilitate direct optical signal processing and light emission, thereby exhibiting remarkable efficiency without necessitating additional optical to electrical conversions.\cite{peng2022long} A novel class of hybrid TMD-based optoelectronic devices has emerged as a promising candidate for a wide range of applications, including solar cells,\cite{jariwala2017van,singh2017atomically,dias2021excitonic,pradhan2024toward} light-emitting diodes,\cite{shi2023room,swainmonolayer,wang2020highly} photodetectors,\cite{taffelli2021mos2} and lasers.\cite{wen2020excitonic} The need for high quality materials has resulted in the development of several growth techniques that employ specific conditions. In particular, chemical vapor deposition (CVD) and molecular beam epitaxy (MBE) growth techniques have been widely used for the combination of two or more TMD monolayers with different optical properties to design innovative vertical heterojunctions (VHs)\cite{li2024robust,zhu2020one,zhang2022lateral,zhang2021two}  and lateral heterojunctions (LHs).\cite{kundu2021synthesis,zhu2020one,zhang2021two}  Such hybrid structures have recently received considerable focus due to their unique exciton properties, such as moiré interlayer excitons in VHs \cite{miao2021strong} and charge transfer excitons in LHs.\cite{rosati2023interface,rosati2025impact} The synthesis of covalently bonded atomically sharp selenide based LHs \cite{najafidehaghani20211d} also led to the observation of intriguing physical effects.\cite{lamsaadi2023kapitza,beret2022exciton,excitoncollimation,kundu2024electrically} For instance, recent studies have revealed excitonic diode-like behavior in type-II band alignment WSe$_2$-MoSe$_2$ straight LHs, where the transfer of neutral excitons is possible from the high-bandgap TMD monolayer to the low-bandgap TMD monolayer only \cite{beret2022exciton}. This phenomenon gives rise to a negative resistance (analogous to Kapitza resistance),\cite{lamsaadi2023kapitza,shradha20262d} that manifests itself as a discontinuity in the exciton density distribution at the interface between the two materials, offering the unique opportunity to control long range exciton currents \cite{excitoncollimation,shradha20262d}. \\

The vast majority of studies have been performed on selenide-based LHs and have focused exclusively on bright A-exciton-related emission. However, the excitonic landscape in TMDs is rather complex, with the absolute and relative energy levels of spin-dark, momentum-dark and bright exciton depending strongly on the composition and dielectric environment.\cite{poumirol2020unveiling} In this article, we investigate exciton transport through CVD-grown WS$_2$-MoS$_2$ LH, encapsulated in hexagonal boron nitride (hBN). These sulfide-based TMD monolayers exhibit distinct optical properties and thus spectrally resolved PL bands at the interface. This has made possible the analysis of the respective contributions of bright A and lower-energy excitonic states to exciton transport across narrow WS$_2$-MoS$_2$ LHs.  Specifically, micro-Photoluminescence ($\mu$PL) spectroscopy, reveals that narrow WS$_2$-MoS$_2$ LHs establish efficient unidirectional transfer of bright A and lower-energy excitons (X$_{LE}$) from WS$_2$ to MoS$_2$ monolayer, resulting in a significant enhancement of MoS$_2$-related far-field PL intensity in the vicinity of junction. Furthermore, to quantify the excitonic current density experimentally observable at the interface, we introduce the apparent A-exciton current density as a new metric. This metric allows us to confirm the discontinuity of A-exciton current density at the interface indicating that the optical properties of the interface cannot be described by considering only the transport of bright A excitons. Finally, the specific exciton energy configuration at the junction where X$_{LE}$ exciton state of WS$_2$ is situated above the bright A exciton of MoS$_2$ offers a new relaxation path that may allow those excitons to alter the optical properties of LH. 

\section{Results}
\begin{figure*}[!t]
    \centering
    \includegraphics[width=1\linewidth]{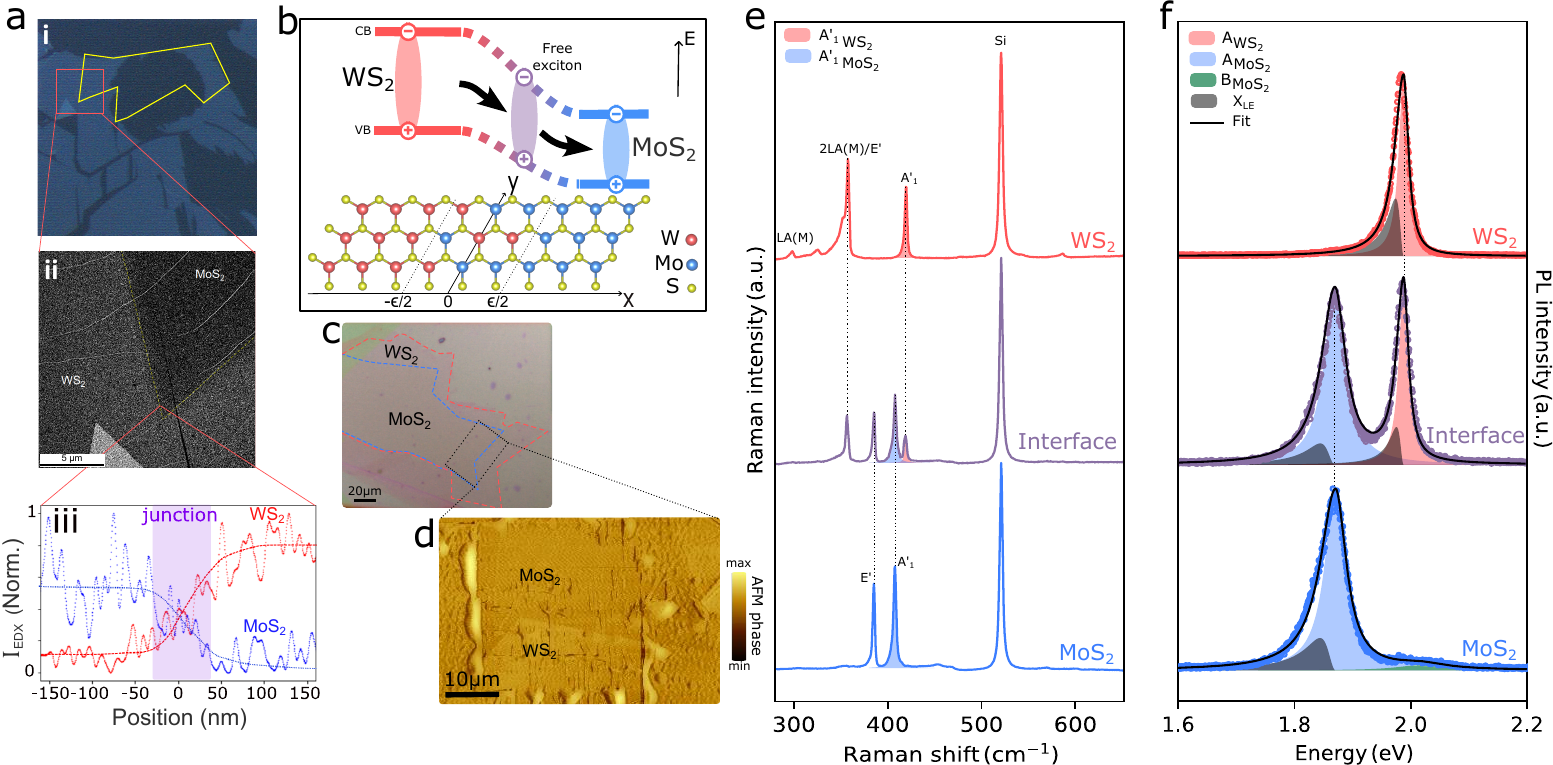}
    \caption{\textbf{Quality Analysis of WS$_2$-MoS$_2$ LHs}. a)-i Optical image of WS$_2$-MoS$_2$ LHs on nitride membrane substrate. The yellow boundaries indicate the interfaces between the two monolayers. a)-ii HAADF-STEM image showing a brighter contrast that corresponds to the lighter material (\textit{i.e.}, MoS$_2$) and a darker contrast that corresponds to the heavier material (\textit{i.e.}, WS$_2$). a)-iii Normalized EDX intensities link to the presence of Mo (red) and W (blue) atoms versus position, showing the varying composition W$_{\xi}$Mo$_{1-\xi}$S$_2$. Dashed lines are guide for the eyes. b) Schematic representation of an abrupt WS$_2$ -MoS$_2$ LH showing a narrow interface with a continuous varying alloy composition, where the bandgap energy continuously increases from one material to the other.  c) Optical image of the hBN-encapsulated LHs deposited on SiO$_2$/Si substrate. The dashed violet lines indicate the LHs and the red dashed lines indicate the boundaries of WS$_2$ monolayer. d) AFM phase map measured in the red square shown in c). e) Typical Raman and f) PL spectra measured on WS$_2$ monolayer, MoS$_2$ monolayer and narrow interface between them. In Raman spectra, the $A'_1$ peak are fitted using a simple Lorentzian functions. Each PL spectrum is fitted using a split-Lorentzian function to account for the presence of sidebands, featuring a broader shape at lower energies. The A-exciton peak is represented by the Lorentzian component aligned with the higher-energy region of the spectrum. The contribution of the lower-energy excitons (X$_{LE}$) is extracted by removing the A-exciton Lorentzian peak from the fitted PL spectrum.}
    \label{fig:charac}
\end{figure*}

\subsection{Sample Preparation and Quality Analysis} \label{section:II}
The WS$_2$-MoS$_2$ LH samples were fabricated by a one-step CVD growth method on a SiO$_2$/Si substrate (see Supporting Information, Sect. 1.1, for more details). Since MoS$_2$ is the most volatile material, MoS$_2$ monolayers grow first, adopting star-shaped forms, and then WS$_2$ monolayers start growing at the periphery of those stars (see Fig.SI1 in the Supporting Information). Water-assisted deterministic transfer using a polydimethylsiloxane (PDMS) stamp \cite{paradisanos2020controlling,jia2016large} was then used to pick up the as-grown CVD LHs from the growth substrate and transfer them to different substrates: (i) a nitride membrane for TEM measurements (see the optical image in Fig.\ref{fig:charac}a-i) and (ii) thick hBN flakes ($\approx 100$~nm) on SiO$_2$/Si substrates. Finally, the hBN-supported sample is fully encapsulated by another $\approx 5$~nm-thick flake of hBN for $\mu$Raman and $\mu$PL spectroscopy (see the optical image in Fig.\ref{fig:charac}c), guaranteeing access to the intrinsic optical properties of TMD monolayers and their heterostructures, while also significantly reducing their inhomogeneous PL broadening.\cite{cadiz2017excitonic}\\

Fig.\ref{fig:charac}a-ii shows a high-angle annular dark-field scanning TEM (HAADF-STEM) of the junction (the images recorded in the red square shown in Fig.\ref{fig:charac}a-i). Manipulating the Z-contrast makes lighter Mo atoms exhibit darker contrast compared to heavier W atoms.\cite{liu2005scanning} From these images, we identified narrow interfaces composed of a W$_{\xi}$Mo$_{1-\xi}$S$_2$ alloy with varying composition (see normalized energy-dispersive X-ray (EDX) intensity line profile in Fig.\ref{fig:charac}a-iii). The interface widths range from  50nm to 100nm and are surrounded on both sides by pure and defect-free MoS$_2$ and WS$_2$. Fig.\ref{fig:charac}c shows an optical image of an hBN-encapsulated WS$_2$-MoS$_2$ sample. An ironing process was performed with a basic AFM-tip to remove any residual nano-bubbles, and preserve intrinsic material properties, and eliminate exciton drift induced by strain \cite{palai2023approaching}. All measurements were conducted at carefully selected, bubble-free junctions. The AFM phase image (see Fig.\ref{fig:charac}d) reveals an abrupt transition from WS$_2$ monolayer to MoS$_2$ML that corresponds to a narrow junction of width less than the spatial resolution given by the diameter of the AFM tip of a few tens of nanometers.\\

Fig.\ref{fig:charac}e shows typical Raman spectra measured on hBN-encapsulated samples using a continuous wave (cw) laser excitation ($\lambda_{ex} = 488 nm$, $P_{ex}\approx 2\ \mu\text{W}$). The Raman signatures of both WS$_2$ and MoS$_2$ monolayers show a highly prominent peak related to the out-of-plane vibration mode ($A'_1$) at 419.3 cm$^{-1}$ and 407.5 cm$^{-1}$, respectively. This mode is not degenerate and is used to identify each TMD monolayer throughout the subsequent sections of this paper. In addition, we can identify the in-plane vibration mode in the MoS$_2$ monolayer signature at 385.1 cm$^{-1}$. Whereas,  this mode is located at 357.7 cm$^{-1}$ in WS$_2$ monolayer, partially overlapping with the second-order longitudinal acoustic mode 2LA(M). The longitudinal acoustic mode LA(M) at 298.2 cm$^{-1}$ can also be seen in WS$_2$ monolayer Raman spectra. Moreover, the two monolayers are highly crystalline as the full width at half-maximum (FWHM) of the two out-of-plane modes are $\approx$ 3.7 cm$^{-1}$ and $\approx$ 2.6 cm$^{-1}$ for WS$_2$ monolayer and MoS$_2$ monolayer, respectively \cite{zhang2015phonon,el2025self}. The Raman signature measured at the interface shows both WS$_2$ monolayer and MoS$_2$ monolayer phonon modes. Importantly, the Raman shift and linewidths of those modes remain unchanged at the narrow interfaces compared to regions farther from the junction. This indicates that the interface width is much smaller than the laser spot size (minimum 500 nm for the shortest wavelength used here).\\

Fig.\ref{fig:charac}f shows the typical spectral PL signatures measured on WS$_2$ and MoS$_2$ monolayers as well as at their heterointerface. A cw laser ($\lambda_{ex} = 532 nm$, $P_{ex}\approx 2\ \mu\text{W}$) was focused onto the sample through a $\times100$ objective (0.9 numerical aperture (NA)). The PL spectra of both monolayers show the presence of sidebands at lower energies. These sidebands originate from the recombination of an ensemble of lower energy excitonic states $\mathbf{E}_{LE}$ including spin and momentum dark excitons (e.g., $X^{KK}_{\downarrow\uparrow}$, $X^{KK'}_{\uparrow\uparrow}$, $X^{K\Lambda}_{\uparrow\uparrow}$)\cite{robert2020measurement, kumar2024strain,feierabend2020brightening, uchiyama2019momentum,lamsaadi2026room}. Spin-forbidden dark excitons, characterized by out-of-plane dipole moments, contribute significantly to the observed sidebands (see Supporting Information, Sect. 2.1). Note that at low laser power densities, photodoping and nonlinear effects are negligible in hBN-encapsulated samples, limiting trion and biexciton contributions to the PL spectra.\cite{nagler2018zeeman,raja2017coulomb}  Thermal broadening at room temperature prevents clear spectral separation of the distinct lower-energy excitonic states; therefore, from now on we refer to all of them as lower energy excitons ($X_{LE}$). To account for the low-energy sidebands, each PL spectrum is fitted with a split-Lorentzian function with a broader profile at low energies (see Supporting Information, Sect. 2.2 for more details). The A-exciton contribution is fitted by the Lorentzian function that aligns with the higher energies of the spectrum. The WS$_2$ and MoS$_2$ PL spectra are dominated by bright A excitons recombination centered at $\approx 1.99$eV (FWHM $\approx$ 20~meV) and $\approx 1.87$eV (FWHM $\approx$ 44.8 meV), respectively. The contribution of $X_{LE}$ excitons is deduced by subtracting the A-exciton Lorentzian peak from the fit of the PL spectrum (see black continuous lines in Fig.\ref{fig:charac}f). Their PL signature is distinctly asymmetric, implying emission from excitonic states at different energies. In WS$_2$, the $X_{LE}$ peak lies more than $50 meV$ below the A-exciton energy, indicating that bright trions, typically expected around $30 meV$ below the A-exciton energy,\cite{molas2019energy} contribute only marginally to PL emission. This energy range coincides with spin-forbidden excitons of out-of-plane dipole orientation,\cite{wang2017plane} which are likely responsible for the observed sideband. In agreement with Raman spectroscopy results, the above-described PL signatures confirm the high crystalline quality of both WS$_2$ and MoS$_2$ monolayers.\cite{mccreary2018and,cadiz2017excitonic} \\

The PL spectrum with the laser spot centered at the interface exhibits two peaks, each corresponding to the radiative recombination of A and X$_{LE}$ excitons in the WS$_2$ and MoS$_2$ monolayers. For such high quality narrow LH, the A-exciton energy and linewidth remain unchanged for both monolayers. In contrast, defective or large interfaces display pronounced variations in the PL spectra, including energy shifts and significant broadening (see examples in Supporting Information, Sect. 1.2 and 1.3). In the following, we will focus on narrow interfaces, thus LHs that support exciton current generation while preserving the intrinsic excitonic properties of the individual TMD monolayers.

\subsection{Study of Narrow WS$_2$-MoS$_2$ LHs}

\subsubsection{Determination of the Interface Position}

\begin{figure}[b!]
    \centering
    \includegraphics[width=0.8\columnwidth]{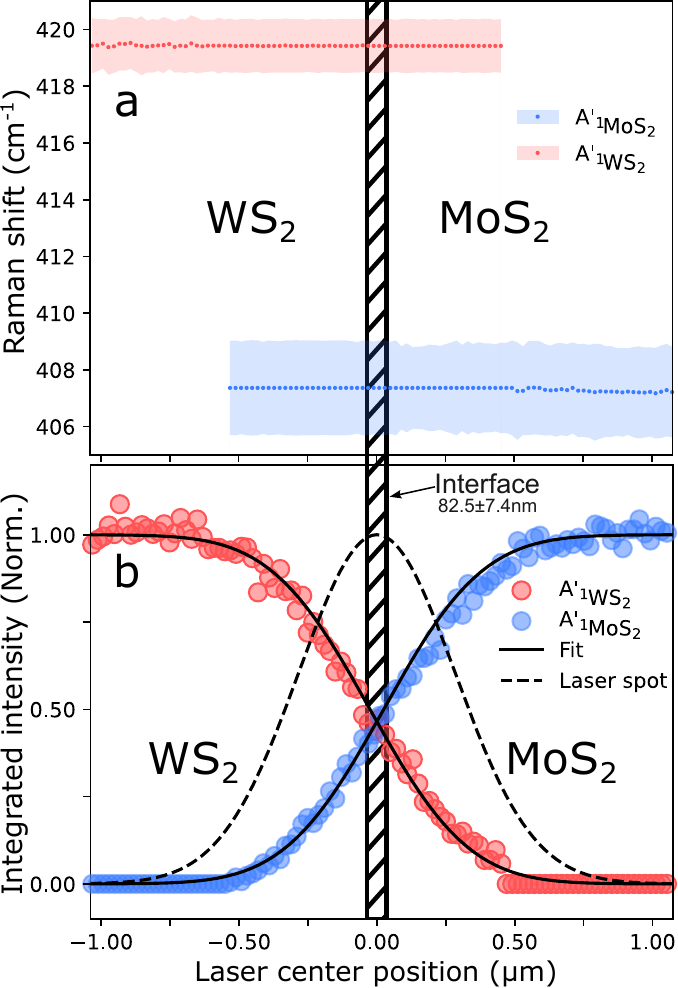}
    \caption{\textbf{Confocal Raman microscopy study of narrow WS$_2$-MoS$_2$ LHs}. Recorded linescan measurements taken perpendicularly to the junction every 50 nm spatial step using a cw laser of $488nm$ wavelength and $w\simeq 564nm$ waist radius. A single Lorentzian function fit is used to extract the Raman peaks ($A'_1$) of WS$_2$ and MoS$_2$ as a function of the laser spot center position. a) Raman shift and FWHM of $A'_1$ out-of-plane phonon of WS$_2$ (red dot and shaded areas) and MoS$_2$ (blue dots and shaded areas). b) Normalized spectrally integrated intensities of $A'_1$ Lorentzian peak of WS$_2$, ($I_{WS_2}^{A'_1} (x_s)$, red dots), and MoS$_2$ ($I_{MoS_2}^{A'_1} (x_s)$, blue dots),  respectively. Each integrated intensity is normalized to its nominal value away from the interface. The solid continuous lines represent the fit from Eqs.\ref{eq:eq1}. The dashed black curve indicates the Gaussian profile of the excitation spot for $x_s=0$. The hatched area represents the spatial extent of the interface.}
    \label{fig:Raman}
\end{figure}

Raman scattering is governed by inelastic light-matter interactions, with both excitation and detection being confined to the spatial extent of the excitation source. Therefore, conventional confocal Raman microscopy can be used to reveal not only the crystal quality of  the TMD monolayers and the sharpness of the LH, as discussed previously, but also to precisely locate the junction position even when it is very narrow. This is of prime importance for precisely quantifying excitonic flux through the junction. To this end, Raman spectra are recorded by scanning the LH perpendicularly by a 50nm step from the WS$_2$ monolayer to MoS$_2$ monolayer. Single Lorentzian functions are used to fit the $A'_1$ Raman peak of both WS$_2$ and MoS$_2$ monolayers. Fig.\ref{fig:Raman}a shows the peak positions and FWHMs (shaded area) of $A'_{1_{WS_2}}$ (red) and $A'_{1_{MoS_2}}$(blue) as a function of the laser center position (x$_s$).  No changes in either the peak positions or the FWHMs are observed confirming the high crystalline quality of both materials near the junction. \\

To estimate the junction width ($\epsilon$) and position, the laser intensity is assumed to follow a Gaussian profile as:
\begin{equation}
    I_{laser}(x,y,x_s)  \propto  e^{-2\frac{(x-x_s)^2+y^2}{w^2}}
    \end{equation}
where $w$ represents the waist radius of the laser spot centered at ($x_s,y_s=0$). The normalized integrated intensities versus laser spot center position are given by (see more details in Supporting Information, Sect. 2.3): 

\begin{equation}
    \centering
    \begin{array}{ll}
    I_{WS_2}^{A'_1} (x_s) =  \frac{1}{2} erfc \left(\sqrt{2}\frac{x_s+\epsilon/2}{w}\right)\\
    I_{MoS_2}^{A'_1} (x_s) = 1-\frac{1}{2} erfc \left(\sqrt{2}\frac{x_s-\epsilon/2}{w}\right)
    \end{array}
    \label{eq:eq1}
\end{equation}
where $erfc$ is the complementary error function. The laser waist radius in this case is $w\simeq 564nm$. 

To determine the exact position of the junction, we plot in Fig.\ref{fig:Raman}b the spectrally integrated intensities $I_{WS_2}^{A'_1} (x_s)$ (red dots) and $I_{MoS_2}^{A'_1} (x_s)$ (blue dots) of the $A'_1$ peak of each material. The intensities are normalized to their respective nominal values away from the junction. One can see that a crossing point takes place when these intensities reach half of their respective nominal values away from the junction, confirming the sharpness of the junction. Indeed, the exact position of the junction is located at that crossing point when the laser spot is illuminating equally the two materials. Eqs.\ref{eq:eq1} are used to fit the spectrally integrated intensities and then estimate the junction width to be $\epsilon = 82.5 \pm 7.4$nm. This value is in good agreement with STEM measurements shown in Fig.\ref{fig:charac}a (iii). We point out that this is not possible with PL scanning, as diffusive excitons spread anisotropically well beyond the spatial extent of the laser spot.\\

In conclusion, this rapid and straightforward method using confocal Raman microscopy provides a powerful tool for precisely identifying the position of narrow interfaces between two TMD monolayers, without requiring more tedious near-field techniques.\cite{beret2022exciton} 

\begin{figure*}
    \centering
    \includegraphics[width=0.7\linewidth]{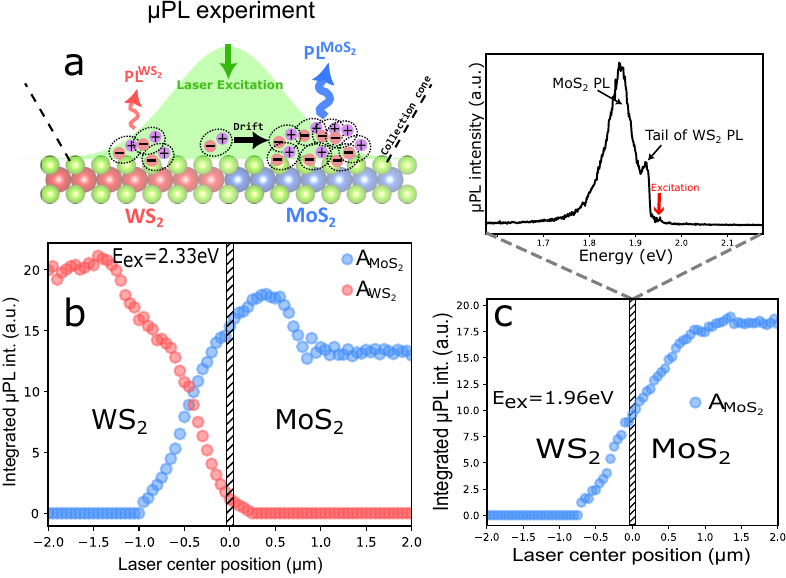}
    \caption{\textbf{$\mu$PL studies of narrow WS$_2$-MoS$_2$ LHs}. a) Schematic illustration of $\mu$PL experiment. $\mu$PL linescan measurements taken perpendicularly to the junction with a 50nm step size using $E_{ex}=2.33eV$ cw laser excitation energy. A single Lorentzian function fit is used to extract b) the integrated intensities of A-exciton Lorentzian peaks of WS$_2$($I_{A_{WS_2}}$, red dots) and MoS$_2$ ($I_{A_{MoS_2}}$, blue dots) as a function of the laser center position. c) gives the same linescan results but with a cw laser of  $E_{ex}=1.96eV$. A typical PL spectrum at the interface is shown in inset. The hatched area represents the extension of the interface estimated using Raman scan of the same line.}
    \label{fig:PL}
\end{figure*}
\subsubsection{Study of exciton transfer through narrow WS$_2$-MoS$_2$ LH}

Following the procedure described above, $\mu$PL spectra were recorded every $50nm$ along a line perpendicular to the junction using a cw laser source ($\lambda_{ex}=532nm$, $P_{ex} \approx 2\mu W$). Fig.\ref{fig:PL}b presents the spectrally integrated intensities (\textit{i.e.}, $I=\int dE I_{PL}(E)$) of A-exciton peaks of WS$_2$ (red dots) and MoS$_2$ (blue dots) as a function of the laser spot center position. These intensity profiles $I^A_{WS_2}$ and $I^A_{MoS_2}$ completely differ from the integrated intensity profiles of the Raman peaks (See Fig.\ref{fig:Raman}b). In particular, when the laser excitation illuminates equally the two materials, $I^A_{WS_2}$ is close to zero, strongly inferior to half of its nominal value away from the junction, and $I^A_{MoS_2}$ has increased to nearly 1.5 times its nominal value away from the junction. We believe that the observed intensity profiles are the far optical field signature of efficient unidirectional exciton transfer from WS$_2$ side to MoS$_2$ side. Indeed, as the laser excitation approaches the interface, excitons are generated in both WS$_{2}$ and MoS$_{2}$ sides of the interface but WS$_{2}$ excitons are forced by the junction energy profile (see Fig.~\ref{fig:charac}b) to transfer into MoS$_{2}$, consequently reducing WS$_{2}$ PL contribution and increasing MoS$_{2}$ brightness:  \cite{beret2022exciton,lamsaadi2023kapitza} this process is illustrated in Fig.~\ref{fig:PL}a. 

To confirm this interpretation, we performed  PL measurement using a $E_{ex}=1.96eV$ ($\lambda_{ex} =633$ nm)  laser excitation i.e. with an energy below WS$_2$ bandgap (see Fig.\ref{fig:PL}c). The generation of excitons within the WS$_2$ monolayer is therefore nearly forbidden (see the inset in Fig.\ref{fig:PL}c), and the transfer of excitonic energy through the junction is strongly reduced. One can see that the MoS$_2$-related $\mu$PL enhancement near the junction is no longer observed (see Fig.\ref{fig:PL}c). 

\section{Data analysis} 
\subsection{Modeling the Excitonic Fluxes at Narrow WS$_2$-MoS$_2$ LH}
To gain a more quantitative understanding of the mechanisms involved during exciton transfer through narrow WS$_2$-MoS$_2$ LHs at room temperature in the linear regime, we need to model the excitonic transport. The following model relies on two assumptions: \cite{lamsaadi2023kapitza}\\
\begin{enumerate}
\item[(i)] In each material, WS$_2$ and MoS$_2$ ($x \le -\epsilon/2$ and $x \ge \epsilon/2$, respectively), each excitonic population (bright A excitons and $X_{LE}$ excitons in both materials) is described by an independent diffusion process. In this case, the steady-state diffusion equation governing the A excitons, which dominate the room-temperature PL emission in both materials, is given by
\begin{multline}
\label{eq:Fokker0} 
    -\vec{\nabla}.\vec{j}^A(\vec{r},\vec{r}_s)  + G(\vec{r},\vec{r}_s) -  \\\left(\gamma^A + \sum_{X \in \mathbf{E}_{LE}} \gamma^{A\rightarrow X} \right)n^A(\vec{r},\vec{r}_s) = 0
\end{multline}
 
The first term account for the diffusion of the A-exciton population, with  $\vec{j}^A(\vec{r},\vec{r}_s)$ the A-exciton current density at the position $\vec{r}(x,y)$ with the laser center being at the position $\vec{r}_s(x_s,y_s=0)$. The current density is purely diffusive in both monolayers and is given by Fick's law, $\vec{j}^A(\vec{r},\vec{r}_s)=-D^A \vec{\nabla}n^A(\vec{r},\vec{r}_s)$, where $n^A(\vec{r},\vec{r}_s)$ and $D^A$ represent the A-exciton spatial density and diffusivity, respectively.
We define the A-exciton intrinsic diffusion length as $L^A=\sqrt{D^A \left [\gamma^A + \sum_{X \in \mathbf{E}_{LE}} \gamma^{A\rightarrow X} \right]^{-1 }}$, where $\gamma^A=\gamma^A_r+\gamma^A_{nr}$ is the probability per unit of time of an exciton A to radiatively or nonradiatively recombine and  $\gamma^{A\rightarrow X}$ represents its probability per unit of time to relax to a lower energy excitonic state $X \in E_{LE}$. The second term  $G(x,y,x_s)$ represents the A-exciton generation rate. Note that the values of $D^A$, $L^A$, $\gamma^A$, and $\gamma^{A\rightarrow X}$ and the amplitude of $G(x,y,x_s)$ depend on the material (WS$_2$ for $x<-\epsilon/2$ and MoS$_2$ for $x>\epsilon/2$). In the following, when necessary, we will indicate the material using subscripts for these quantities: $D^A_{WS_2}$, $L^A_{WS_2}$, etc. Since the LH system is one-dimensional, we will work in the following with the integrated current density $\phi^A(x,x_s)\vec{u}_x = \int dy\, \vec{j}^A(x,y,x_s,y_s=0)$ and the integrated density $N^A(x,x_s) = \int dy\, n^A(x,y,x_s,y_s=0)$. Integrating Eq.\eqref{eq:Fokker0} yields
\begin{multline}
	\label{eq:Fokker1} 
	-\frac{\partial \phi^A(x,x_s)}{\partial x}  +\int dy G(x,y,x_s,y_s=0) \\-  \left(\gamma^A + \sum_{X \in \mathbf{E}_{LE}} \gamma^{A\rightarrow X} \right)N^A(x,x_s) = 0
\end{multline}

\item[(ii)] The interfacial region ($-\epsilon/2 \le x \le \epsilon/2$ ) exhibits a continuous compositional gradient. In this case, in addition to the diffusion current, excitons endure a drift current due to the LH band gap profile (see Fig.\ref{fig:charac}b).\cite{lamsaadi2023kapitza}. We assume that the drift velocity is uniform within the interface and that the generation and recombination of excitons inside the interface are negligible. This last assumption is motivated by the absence of Raman or PL signatures specific to the interface, i.e. signatures that differ from those of WS$_2$ or MoS$_2$.  Hence, the stationary A-exciton current density inside the junction is independent of $x$ and can be written as
\begin{multline}
	\label{eq:Fokker2} 
	\phi^A(x_s) = -D^A_{int} \frac{\partial N^A(x,x_s)}{\partial x} + {v_d} N^A(x,x_s) 
\end{multline}
where $v_d$ is the drift velocity and $D_{int}^A$ represents the A-exciton  diffusivity in the LH. 
\end{enumerate}

Solving Eqs.\eqref{eq:Fokker1} and \eqref{eq:Fokker2} and using the continuity of the A-exciton density and current density at $x=-\epsilon/2$ and $x=\epsilon/2$, we deduce the current density inside the LH (see the demonstration in the Supporting Information, Sect. 3.2).
\begin{equation}
\begin{aligned}
\phi^A(x_s) \propto {}&
\exp\left[
\frac{x_s+\epsilon/2}{L^A_{WS_2}}
+
\frac{w^2}{8 {L^A_{WS_2}}^2}
\right] \\
&\times \operatorname{erfc}\left(
\frac{\sqrt{2}\left(x_s+\epsilon/2\right)}{w}
+
\frac{w}{2\sqrt{2}L^A_{WS_2}}
\right)
\end{aligned}
\label{eq:flux}
\end{equation}
 
Eq.\eqref{eq:flux} is an expression derived from a theoretical model based on independent A-exciton dynamics and the assumption stated above.

\subsection{Measuring the Experimental Excitonic Fluxes at WS$_2$-MoS$_2$ LH}

\begin{figure*}
    \centering
    \includegraphics[width=0.8\linewidth]{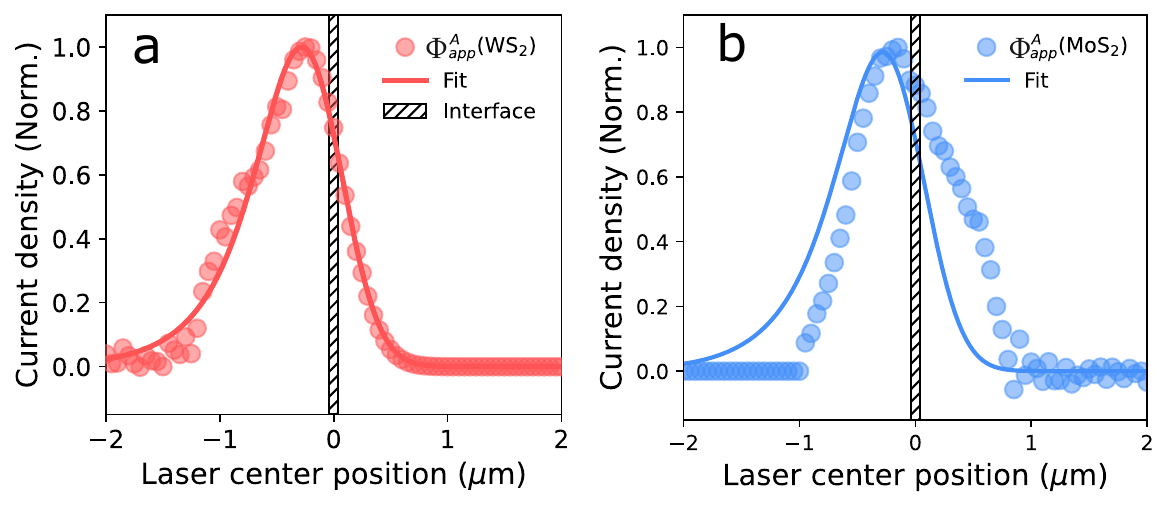}
    \caption{\textbf{Exciton current density at the narrow WS$_2$-MoS$_2$ interface.} (a,b) Apparent current density of A excitons at WS$_2$ side of the interface ($\Phi^{A_{WS_2}}_{app}$, red circles) for far-field excitation source ($\lambda=532nm$, $w\simeq 582.5nm$).  The solid lines represent fits obtained using the expected A-exciton population profile given in Eq.\ref{eq:flux}. The hatched area represents the extension of the interface.}
    \label{fig:flux}
\end{figure*}

Interestingly, the A-exciton current densities $\phi^A(x=-\epsilon/2,x_s)$ and $\phi^A(x=\epsilon/2,x_s)$ at the interface boundaries as a function of the laser source position can be deduced directly from the experimental PL data. Experimentally, the PL intensities in WS$_2$ and MoS$_2$ depend on the A-exciton density according to the following expression:
\begin{equation}
	\centering
	I^{A}_{mat}(x_s)= C^{A} \int dx\gamma^{A}_{r} N^A(x,x_s)
\end{equation}
where $C^A$ is a geometrical factor accounting for the photon-collection efficiency of the experimental setup, determined mainly by the numerical aperture of the objective and the exciton dipole orientation. Both $C^A$ and $\gamma^{A}$ depend on the material, and $I^{A}_{mat}(x_s)$ is the integrated PL intensity of the A-exciton peaks in the material, with mat $\in$ \{WS$_2$, MoS$_2$\}. 

We propose to introduce the experimentally detectable fraction of the exciton current as
\begin{equation}
\Phi^A_{\mathrm{app}}(x,x_s) = C^A \eta^A \phi^A(x,x_s) \label{eq:Phi}
\end{equation}
with $\eta^A$, the internal quantum efficiency given by 
\begin{equation}
\eta^A = \frac{\gamma_r^A}{\gamma^A + \sum_{X \in \mathbf{E}_{LE}} \gamma^{A\rightarrow X}}
\end{equation}

In the following, we will refer to $\Phi^A_{\mathrm{app}}$ as the apparent exciton current. By independently integrating Eq.\ref{eq:Fokker1} in WS$_2$ and in MoS$_2$, the apparent current densities on either side of the junction $\Phi^{A}_{app}(x=-\epsilon/2,x_s)$ and $\Phi^{A}_{app}(x=\epsilon/2,x_s)$ can be expressed  in terms of solely experimentally accessible quantities (see demonstration in Supporting Information, Sect.  3.3).
\begin{equation}
\label{eq:app}
\adjustbox{max width=\columnwidth}{%
  \(\displaystyle
    \Phi^{A}_{\mathrm{app}}(x=-\epsilon/2,x_s)
    = \frac{I_{A_{WS_2}}^{\infty}}{2}
      \operatorname{erfc}\!\left(\sqrt{2}\,\frac{x_s+\epsilon/2}{w}\right)
      - I_{A_{WS_2}}(x_s)
  \)%
}
\end{equation}

\begin{equation}
\label{eq:app2}
\adjustbox{max width=\columnwidth}{%
  \(\displaystyle
    \Phi^{A}_{\mathrm{app}}(x=\epsilon/2,x_s)
    = I_{A_{MoS_2}}^{\infty}
      \left[
        \frac{1}{2}\operatorname{erfc}\!\left(\sqrt{2}\,\frac{x_s-\epsilon/2}{w}\right)
        - 1
      \right]
      + I_{A_{MoS_2}}(x_s)
  \)%
}
\end{equation}
where $I_{A_{WS_2}}^{\infty}$ and $I_{A_{WS_2}}^{\infty}$ denote the nominal integrated PL intensities measured sufficiently far from the junction in the WS$_2$ and MoS$_2$ regions, respectively.\\

It is important to note that our theoretical model implies equality of the exciton current densities on both sides of the interface, $\phi^A(x=-\epsilon/2,x_s) = \phi^A(x=\epsilon/2,x_s)$. However, because the coefficient $C^A \eta^A$ in Eq.~\eqref{eq:Phi} is material-dependent, the amplitudes of $\Phi^{A}_{app}(x=-\epsilon/2,x_s)$ and $\Phi^{A}_{app}(x=\epsilon/2,x_s)$ cannot be directly compared. For this reason, in the following, we will study the normalized apparent current densities.\\

We use Eqs.\eqref{eq:app} and \eqref{eq:app2}, as well as the experimental data shown in Fig.\ref{fig:PL}b, to calculate the apparent A-exciton current densities on the WS$_2$ and MoS$_2$ sides of the junction.
Figs.\ref{fig:flux}a and b show $\Phi^{A}_{app}(x=-\epsilon/2,x_s)$ (red circles) and $\Phi^{A}_{app}(x=\epsilon/2,x_s)$ (blue circles), the apparent A-exciton current densities on the WS$_2$ and MoS$_2$ sides of the junction, respectively. On both sides, $\Phi^{A}_{app}$ is positive, which confirms the unidirectional transfer of A excitons from WS$_2$ to MoS$_2$. The fitted theoretical profile (red solid line) shown in Fig.\ref{fig:flux}a is in good agreement with the apparent current density obtained from the experimental data. Hence, the theoretical model accurately captures the A-exciton diffusion dynamics in the WS$_2$ region. In particular, the good agreement between theory and experiment supports our assumption that the A-exciton population in WS$_2$ is described by a diffusion process that is independent of the processes occurring within the interface region. Indeed, for A excitons created in WS$_2$, the interface affects their diffusion up to $x=-\epsilon/2$ only through the boundary conditions. Moreover, fitting the normalized apparent current density with Eq.\eqref{eq:flux} yields an exciton diffusion length of approximately $389.5nm$ in WS$_2$, in good agreement with experimental values reported in the literature.\cite{zipfel2020exciton}

Fig.\ref{fig:flux}b displays the theoretical profile calculated using Eq.\eqref{eq:flux} and the exciton diffusion length in WS$_2$ extracted from the analysis of $\Phi^{A}_{app}(x=-\epsilon/2,x_s)$. We can see that our theoretical model fails to reproduce the apparent current density measured on the MoS$_2$ side of the interface. This shows that at least one of the assumptions we made to establish our model is questionable. In particular, since a significant fraction of the A excitons reaching $x=\epsilon/2$ on the MoS$_2$ side come from the interface, we are inclined to question the assumptions we made for the interface. In the range $-2\,\mu\mathrm{m} \lesssim x_s \lesssim -0.2\,\mu\mathrm{m}$, the apparent current density $\Phi^{A}_{app}(x=\epsilon/2,x_s)$ is smaller than the theoretical value, suggesting that a fraction of the WS$_2$ A excitons are not transferred to the MoS$_2$ A-exciton population. In contrast, in the range $0\,\mu\mathrm{m} \lesssim x_s \lesssim 1\,\mu\mathrm{m}$, the apparent current density $\Phi^{A}_{app}(x=\epsilon/2,x_s)$ is higher than the theoretical value, suggesting that a fraction of the MoS$_2$ A excitons is generated within the interface itself. 

\begin{figure*}[t]
    \centering
    \includegraphics[width=0.8\linewidth]{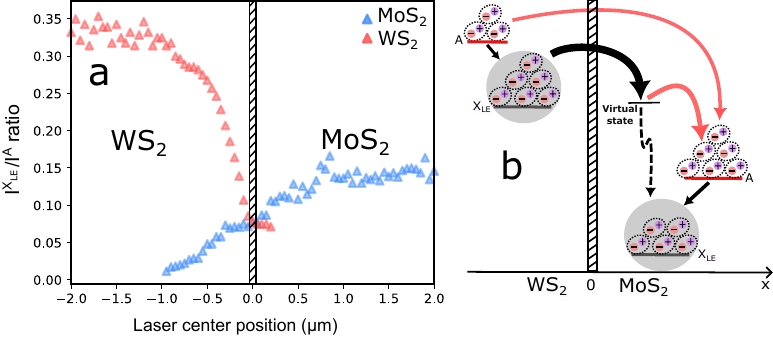}
    \caption{\textbf{Transfer of lower-energy excitons at the narrow WS$_2$-MoS$_2$ interface.} Ratio of the integrated PL intensity of the lower-energy exciton to that of the A exciton ($I^{X_{\mathrm{LE}}}/I^{\mathrm{A}}$) as a function of laser spot position for WS$_2$ (red triangles) and MoS$_2$ (blue triangles). The ratio is extracted from the PL spectrum recorded at each position. (c) Diagram showing possible energy transfer channels at the interface of diverse excitonic populations.}
    \label{fig:ratio}
\end{figure*}

\subsection{Discussion}
In our model, we assume that exciton generation and recombination within the interface are negligible. However, transfer across the junction from low-energy excitons ($X_{LE}$) to A excitons, or from A excitons to $X_{LE}$, would be energetically favorable from WS$_2$ to MoS$_2$. To address these possibilities, Fig.\ref{fig:ratio}a displays the $I^{X_{LE}}/I^{A}$ intensity ratio in the PL emission of each material as a function of the laser spot center position. As the laser spot approaches the junction from the WS$_2$ side, this ratio starts to drop significantly (see red triangles). This indicates a depletion of the $X_{LE}$ population in WS$_2$ as the source approaches the junction. A similar but less pronounced decrease is observed for MoS$_2$ (see blue triangles). Using our theoretical model, we have verified that such a drop cannot be explained by the difference in diffusion lengths between low-energy excitons ($X_{LE}$) and A excitons. Thus, we attribute this behavior to a possible transfer between the A-exciton and $X_{LE}$ populations within the interface. As illustrated in Fig.\ref{fig:ratio}c, such transfers may occur through two possible pathways:
\begin{itemize}
    \item from the A-exciton population in WS$_2$ to the $X_{LE}$ dark-exciton population in MoS$_2$: this transfer would explain why $\Phi^{A}_{app}(x=\epsilon/2)$ is smaller than the theoretical prediction in the region $-2\,\mu\mathrm{m} \lesssim x_s \lesssim -0.2\,\mu\mathrm{m}$.
    \item from the $X_{LE}$ dark-exciton population in WS$_2$ to the A-exciton population in MoS$_2$: this transfer would explain why $\Phi^{A}_{app}(x=\epsilon/2)$ is greater than the theoretical prediction in the region $0\,\mu\mathrm{m} \lesssim x_s \lesssim 1\,\mu\mathrm{m}$.
\end{itemize}
   
\section{Conclusion}
In this study, we discuss a new excitonic transport phenomenon in a high-quality, narrow WS$_2$-MoS$_2$ LH encapsulated in hBN. We have shown that this type of LH supports high excitonic currents of bright A excitons and lower-energy excitons from WS$_2$ to MoS$_2$. Moreover, by examining changes in the various components of PL emission, we uncover a difference in the amplitudes of those excitonic currents, with lower-energy excitons being transferred more efficiently than bright A excitons from WS$_2$ to MoS$_2$. This, combined with the new relaxation pathways that exist at the junction, alters the steady-state exciton population in MoS$_2$. High-quality LHs provide an additional degree of freedom for controlling and manipulating excitonic states and currents. This finding has the potential to be an indispensable asset for the design of the next generation of room-temperature excitonic devices and computing systems that will use both bright and dark excitons as information carriers.

\medskip
%\textbf{Supporting Information} \par %Please delete the Suppporting Information statement if it is not applicable. Please supply Supporting Information in another file. Supporting information should not be provided in .tex format
%Supporting Information is available from the Wiley Online Library or from the author.

% Acknowledgements
\medskip
\textbf{Acknowledgements} \par %delete if not applicable))
This work was financially supported by the COLMAR NanoX Project. The research project “2DHeteroThM” is implemented in the framework of H.F.R.I call “3rd Call for H.F.R.I.'s Research Projects to Support Faculty Members \& Researchers” (Lateral heterostructures of two-dimensional transition metal dichalcogenides: synthesis and thermomechanical properties, Project No: 26296) is gratefully acknowledged.

\medskip
\textbf{Author Contributions}\par
D.M.M, V.P, G.K., K.P., and I.P. fabricated the lateral heterostructures. H.L., K.M., and V.S. prepared the samples. H.L., K.M., J.-M.P., G.A., and A.C. performed the optical experiments. N.G. and J.V. performed transmission electron microscopy. H.L., N.C., and J.-M.P. carried out the theoretical modeling. H.L., K.M., V.S., A.C., G.A., L.L., P.R., G.K., K.P., I.P., X.M., N.C., A.B., V.P., and J.-M.P. analyzed the data and drew the conclusions. K.W. and T.T. supplied the hBN crystals.\\
% References

\medskip
\textbf{Conﬂict of Interest} \par
The authors declare no conﬂicts of interest.

\medskip
\textbf{Data Availability Statement} \par 
The data that support the findings of this study are available from the corresponding author upon reasonable request.

\bibliography{apssamp}% Produces the bibliography via BibTeX.

\bibliographystyle{ieeetr}
\end{document}